\PassOptionsToPackage{pdftex}{graphicx}
\documentclass{jps-cp}
\usepackage{txfonts}
\usepackage{longtable}
\usepackage{float}
\usepackage{xcolor}
\usepackage{url}

\newcommand{\orcid}[1]{%
	\mbox{%
		\pdfstartlink height 9pt depth 1pt user{/Subtype /Link /A << /S /URI /URI (https://orcid.org/#1) >>}%
		\includegraphics[width=9pt]{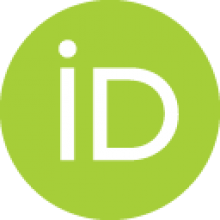}%
		\pdfendlink%
	}%
}

\makeatletter
\newcommand{\colorcaption}[2][]{%
	\begingroup%
	\renewcommand{\@caption@fignum@sep}{ (Color online). }%
	\caption[#1]{#2}%
	\endgroup%
}
\makeatother

\title{Effect of configuration mixing on the evolution of the $3/2^-_1$ and $5/2^-_1$ states in $^{99-131}$In isotopes}

\author{Deepak Patel \orcid{0000-0002-7669-1907},$^{1}$ Yutaka Utsuno \orcid{0000-0001-5404-7320},$^{2,1}$ Noritaka Shimizu \orcid{0000-0003-1638-1066},$^{3,1}$ Praveen C. Srivastava \orcid{0000-0001-8719-1548}$^{4}$}

\inst{$^{1}$Center for Nuclear Study, University of Tokyo, 7-3-1 Hongo, Bunkyo-ku, Tokyo 113-0033, Japan \\
	$^{2}$Advanced Science Research Center, Japan Atomic Energy Agency, Tokai, Ibaraki 319-1195, Japan \\
	$^{3}$Center for Computational Sciences, University of Tsukuba, 1-1-1, Tennodai Tsukuba, Ibaraki 305-8577, Japan \\
	$^{4}$Department of Physics, Indian Institute of Technology Roorkee, Roorkee 247667, India}

\email{patel@cns.s.u-tokyo.ac.jp, utsuno.yutaka@jaea.go.jp, shimizu@nucl.ph.tsukuba.ac.jp, praveen.srivastava@ph.iitr.ac.in}

\abst{{\bf Abstract:} Systematic shell-model calculations are performed to investigate the structural evolution of the $3/2^-_1$ and $5/2^-_1$ states in the odd-$A$ $^{99-131}$In isotopes. Analysis of their wave-function decomposition through overlap probabilities shows that the $3/2^-_1$ states retain substantial $\pi(p_{3/2}^{-1})$ character, with significant configuration mixing in the mid-shell region, while the $5/2^-_1$ states show a stronger departure from the $\pi(f_{5/2}^{-1})$ configuration just beyond the neutron shell closures, driven by collective configurations. The enhanced configuration mixing around $N=70$ contributes to the lowering of the excitation energies of both states in this region.}

\kword{Configuration mixing, Effective single-hole energy, Overlap probability}

\begin{document}
	\maketitle
	
	\vspace{-5.5mm}
	
	\section{Introduction} \label{section1}
	
	The nuclear structure around the doubly magic $^{100,132}$Sn region provides an important testing ground for studying shell evolution and the changing character of single-particle-like states \cite{Vernon_nature, Yordanov, Jones, Chen}. In particular, the odd-mass indium (In) isotopes, with one proton hole relative to the $Z=50$ shell closure, offer a useful opportunity to investigate the evolution of proton-hole-like states through the neutron shell between $N=50$ and 82. In the previous study \cite{Patel_In}, large-scale shell-model calculations have shown that these states cannot in general be regarded as pure single-hole configurations, as their structure is modified by configuration mixing with neutron excitations and other proton-hole configurations. In particular, the $9/2^+$ ground states (g.s.) and $1/2^-_1$ states were studied in detail.
	
	Among the low-lying states in $^{99-131}$In, the $3/2^-_1$ and $5/2^-_1$ states exhibit structural features distinct from those of the $9/2^+_{\rm g.s.}$ and $1/2^-_1$ states. Although the $9/2^+_{\rm g.s.}$ and $1/2^-_1$ states show significant configuration mixing in the mid-shell region, they preserve their single-hole character to a large extent throughout the entire isotopic chain \cite{Patel_In}. In contrast, the $3/2^-_1$ and $5/2^-_1$ states exhibit different degrees of deviation from their respective single-hole configurations, with configuration mixing becoming particularly relevant away from the neutron shell closures. The $3/2^-_1$ state retains substantial single-hole character over a broad range of isotopes, while the $5/2^-_1$ state exhibits a stronger influence of collective configurations, particularly that of $\pi(p_{1/2}^{-1})\otimes2^+_1$ \cite{Patel_In}.
	
	In this work, we focus on the role of configuration mixing in the evolution of the $3/2^-_1$ and $5/2^-_1$ states in $^{99-131}$In isotopes in more detailed way. Using shell-model calculations, we examine their wave-function composition, excitation energies, seniority fraction and effective single-hole energies along the isotopic chain. Particular attention is paid to show how neutron collectivity and the coupling of different proton-hole configurations modify the single-hole character of these states. This provides a complementary view of the structural evolution of both proton-hole-like states in the In isotopes.

	\section{Formalism}	\label{section2}

	In our shell-model calculations, we have considered $^{78}$Ni as an inert core and restricted the proton configurations to one-proton-hole configurations relative to the $Z=50$ shell closure. The proton valence space consists of the $0f_{5/2}$, $1p_{3/2}$, $1p_{1/2}$, and $0g_{9/2}$ orbitals, while the neutron valence space includes the $1d_{5/2}$, $2s_{1/2}$, $1d_{3/2}$, $0g_{7/2}$, and $0h_{11/2}$ orbitals. The neutron-neutron interaction is taken from SNBG1 \cite{SNBG1}, while the proton-neutron interaction is based on a variant of the V$_{\rm MU}$ interaction \cite{Utsuno}. The proton single-particle energies are adjusted to reproduce the corresponding single-hole states in $^{131}$In \cite{Vaquero}, while the neutron single-particle energies are adjusted to reproduce the energies of $^{101}$Sn as predicted by SNBG1 interaction. The calculations are performed without any further truncation using the shell-model code KSHELL \cite{KShell}. Further details of the effective interaction are given in Ref. \cite{Patel_In}.

	\section{Results and Discussions} \label{section3}
	
\begin{figure}
		\centering
		\includegraphics[width=42.1mm]{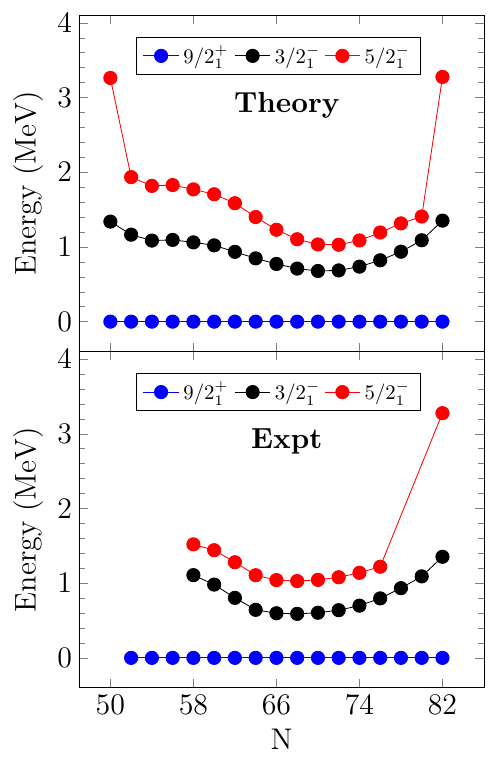}
		\includegraphics[width=45.15mm]{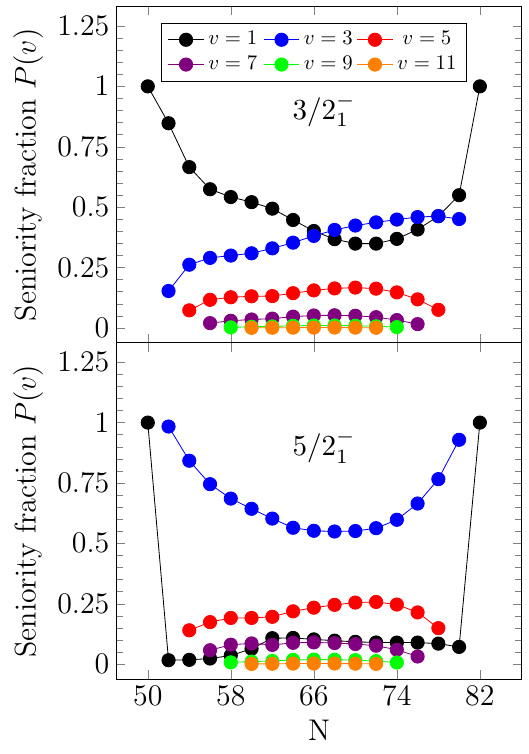}
		\includegraphics[width=43.0mm]{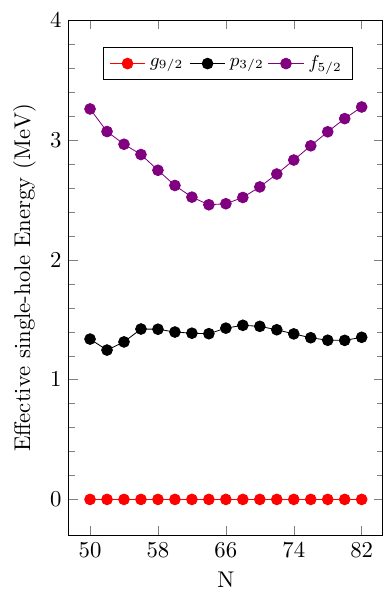}
		\caption{Experimental and calculated excitation energies of the $9/2^+_{\mathrm{g.s.}}$, $3/2^-_1$, and $5/2^-_1$ states in odd-$A$ In isotopes (left), seniority fraction of the $3/2^-_1$ and $5/2^-_1$ states (middle), and effective single-hole energies of $\pi p_{3/2}$ and $\pi f_{5/2}$ relative to $\pi g_{9/2}$ (right). Here, the data for each case are the same as those reported in \cite{Patel_In}.}
		\label{spectra+seniority+ESPE}
	\end{figure}

	In this section, we first briefly discuss the excitation energies and seniority fractions of the $3/2^-_1$ and $5/2^-_1$ states and the effective single-hole energies of the $\pi p_{3/2}$ and $\pi f_{5/2}$ orbitals (see Fig. \ref{spectra+seniority+ESPE}), as also detailed in \cite{Patel_In}. We then examine the structures of these states through wavefunction decomposition in terms of overlap probabilities and assess the degree of configuration mixing in each state.
	
	\vspace{-1mm}
	
	\vspace{-1mm}

	As shown in the left panel of Fig. \ref{spectra+seniority+ESPE}, the shell-model calculated energies of the $9/2^+_{\mathrm{g.s.}}$, $3/2^-_1$, and $5/2^-_1$ states are in reasonable agreement with the experimental data. The seniority number $v$ is the number of unpaired particles that are not coupled pairwise to angular momentum $J=0$ \cite{Racah, Flowers}. The middle panel of Fig. \ref{spectra+seniority+ESPE} shows the fraction of the wave function associated with each seniority value, denoted by $P(v)$. In the present model space, the proton seniority is fixed at $v_p=1$; hence, the $v=1$ component corresponds to a proton hole coupled to a seniority-zero neutron configuration, while higher-seniority components involve nonzero neutron seniority. For the $3/2^-_1$ states, the seniority fractions generally follow the hierarchy $P(1)>P(3)>P(5)>P(7)>\cdots$, except in the mid-shell region, particularly for $N=68$--76, where the $P(1)$ fraction decreases notably. For the $5/2^-_1$ states, the $v=1$ component is dominant only at the neutron shell closures, while away from the shell closures the higher-seniority fractions generally follow the hierarchy $P(3)>P(5)>P(7)>\cdots$. These trends are consistent with an important role of pairing correlations. In contrast, this decreasing hierarchy is not observed for the $11/2^-_1$ states in the neighboring odd-$A$ Cd isotopes, where strong seniority mixing occurs away from the shell closures and the $v=5$ component is largest in $^{105-125}$Cd \cite{Patel_Cd}. The right panel of Fig. \ref{spectra+seniority+ESPE} shows the effective single-hole energies $\epsilon({j_p^{-1}})$ of the $\pi p_{3/2}$ and $\pi f_{5/2}$ orbitals relative to the $\pi g_{9/2}$ orbital, calculated as \cite{Patel_In}
	\begin{equation}
		\epsilon({j_p^{-1}}) = \epsilon^0({j_p^{-1}}) - \sum_{j_n} V^m_{pn}(j_p, j_n) n_{j_n},
		\label{espe}
	\end{equation}
	where $n_{j_n}$ is the actual neutron occupancy of the $j_n$ orbital for the $0^+_{\rm g.s.}$ state of the neighboring even-$A$ tin isotopes, and $j_p$ denotes the corresponding proton orbital. The monopole matrix element between the proton and neutron orbitals is given by
	\begin{equation}
		V^m_{pn}(j_p, j_n) = \displaystyle \frac{\sum_{J=|j_p-j_n|}^{j_p+j_n}(2J+1)V_J(j_p j_n j_p j_n)}{(2j_p+1)(2j_n+1)}, 
		\label{monopole_mat}
	\end{equation}
	where $\epsilon^0({j_p^{-1}})$ is the bare single-hole energy of the $j_p$ orbital.

	We now analyze the overlap probabilities for the $3/2^-_1$ and $5/2^-_1$ states, which provide complementary information by identifying the specific proton-hole and neutron-state configurations contributing to these states and can be defined as \cite{Patel_In}
	\begin{equation}
		\left| \langle \beta | \alpha \rangle \right|^2 =
		\mathcal{N}^2 \frac{2J'+1}{2J+1} C^2S_j(\omega J,\omega' J'),
		\label{eq:overlap_prob}
	\end{equation}
	where $C^2S_j(\omega J,\omega' J')$ is the spectroscopic factor for the one-proton pickup reaction $^{A+1}$Sn($d,^3$He)$^A$In, and $\mathcal{N}=1$. Here, $|\alpha\rangle$ denotes the shell-model wave function of the state in the odd-$A$ In isotope, while $|\beta\rangle$ denotes the proton-hole configuration formed by coupling a proton hole in orbital $j$ to the wave function of a state in the neighboring even-$A$ Sn isotope. The spins of the states in the odd-$A$ In and even-$A$ Sn isotopes are denoted by $J$ and $J'$, respectively.
	
	\vspace{-3.71mm}

	\begin{figure}
		\centering
		\includegraphics[width=65.5mm]{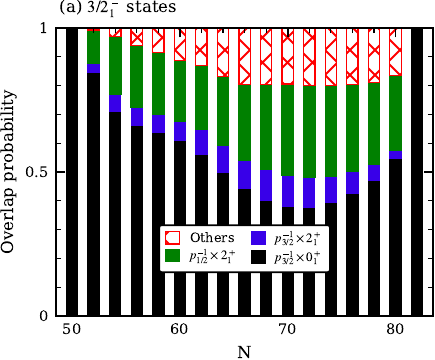}
		\includegraphics[width=65.5mm]{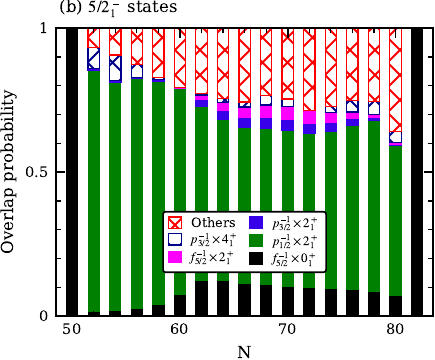}
		\caption{Overlap probabilities of the (a) $3/2^-_1$ and (b) $5/2^-_1$ states with a few dominant configurations.}
		\label{figure2_over}
	\end{figure}
	
	\vspace{-5.11mm}

	Figure \ref{figure2_over} shows the overlap probabilities of the $3/2^-_1$ and $5/2^-_1$ states for different proton-hole and neutron-state configurations. As shown in Fig. \ref{figure2_over}(a), the $(p_{3/2}^{-1}\otimes 0^+_1)$ configuration accounts for more than 50\% of the $3/2^-_1$ wave function, except in the mid-shell region, particularly for $N=68$--76, where its contribution decreases notably. This behavior closely follows the $v=1$ component of the seniority fraction shown in Fig. \ref{spectra+seniority+ESPE}. Comparing the theoretical and experimental $3/2^-_1$ excitation energies in Fig. \ref{spectra+seniority+ESPE}, we observe a dip in the mid-shell region that is not reflected in the effective single-hole energies of the $\pi p_{3/2}$ orbital. This behavior is associated with enhanced configuration mixing involving other proton-hole and neutron-state configurations (see Fig. \ref{figure2_over}(a)), which is stronger for the $3/2^-_1$ states than for the $9/2^+_{\mathrm{g.s.}}$ states discussed in Ref. \cite{Patel_In}. Such configuration mixing contributes to the lowering of the $3/2^-_1$ excitation energies in the mid-shell region.
	
	For the $5/2^-_1$ states, the $(f_{5/2}^{-1}\otimes 0^+_1)$ configuration dominates only at the neutron shell closures, where the states exhibit pure single-hole character. Away from the shell closures, however, its contribution decreases sharply, following a trend similar to that of the $v=1$ seniority fraction. Instead, the $(p_{1/2}^{-1}\otimes 2^+_1)$ configuration becomes dominant, contributing more than 50\% in each isotope. As shown in Fig. \ref{figure2_over}(b), its contribution is slightly smaller in the very neutron-rich isotopes, such as $^{129}$In, than in the very neutron-deficient isotopes, because the $(g_{9/2}^{-1}\otimes 5^-_1)$ and $(g_{9/2}^{-1}\otimes 7^-_1)$ configurations together contribute about 17.5\% in $^{129}$In. Their combined contribution decreases toward the mid-shell region. Furthermore, the theoretical and experimental excitation energies of the $5/2^-_1$ states in Fig. \ref{spectra+seniority+ESPE} show a sudden decrease away from the neutron shell closures, which is again not reflected in the effective single-hole energies of the $\pi f_{5/2}$ orbital, where the energy decreases only gradually. This behavior is associated with the large contribution of the $(p_{1/2}^{-1}\otimes 2^+_1)$ configuration, together with mixing involving other proton-hole and neutron-state configurations.

	\section{Summary and Conclusions} \label{section4} 
	
	We have investigated the effect of configuration mixing on the evolution of the single-hole-like $3/2^-_1$ and $5/2^-_1$ states across the odd-$A$ $^{99-131}$In isotopes. In our previous work \cite{Patel_In}, we mainly focused on the evolution of the $1/2^-_1$ states, whereas here we analyze the structure of the $3/2^-_1$ and $5/2^-_1$ states through overlap probabilities by decomposing their wave functions into different configurations. We find that, for the $3/2^-_1$ states, larger configuration mixing in the mid-shell region compared to the $9/2^+_{\rm g.s.}$ state leads to a reduction in their energies. However, for the $5/2^-_1$ states, the dominance of collective character with $(p_{1/2}^{-1}\otimes 2^+_1)$ configuration lead to a sudden decrease in their energies just away from the neutron shell closures.

	\section*{{Acknowledgments}}

	We acknowledge support from JSPS KAKENHI (Grant Numbers 26K24536, 25K07330 and 25K00995) and the Miyabi supercomputer system at the Information Technology Center, The University of Tokyo for providing the computing resources.


\begin{thebibliography}{50}
		
		
		\bibitem{Vernon_nature} A. R. Vernon, R. F. Garcia Ruiz, T. Miyagi, C. L. Binnersley, J. Billowes $et$ $al.$,
		{\color{magenta}
			\pdfstartlink attr{/Border [0 0 0]} user{/Subtype /Link /A << /S /URI /URI (https://doi.org/10.1038/s41586-022-04818-7) >>}%
			Nature \textbf{607}, 260 (2022).%
			\pdfendlink}
		
		\bibitem{Yordanov} D. T. Yordanov, L. V. Rodr\'{\i}guez, D. L. Balabanski, J. Biero\'{n} $et$ $al.$,
		{\color{magenta}
			\pdfstartlink attr{/Border [0 0 0]} user{/Subtype /Link /A << /S /URI /URI (https://doi.org/10.1038/s42005-020-0348-9) >>}%
			Commun Phys {\bf 3}, 107 (2020).%
			\pdfendlink}
		
		\bibitem{Jones} K. L. Jones, A. S. Adekola, D. W. Bardayan, J. C. Blackmon, K. Y. Chae $et$ $al.$,
		{\color{magenta}
			\pdfstartlink attr{/Border [0 0 0]} user{/Subtype /Link /A << /S /URI /URI (https://doi.org/10.1038/nature09048) >>}%
			Nature {\bf 465}, 454 (2010).%
			\pdfendlink}
		
		\bibitem{Chen} Z. Q. Chen, Z. H. Li, H. Hua, H. Watanabe, C. X. Yuan $et$ $al.$,
		{\color{magenta}
			\pdfstartlink attr{/Border [0 0 0]} user{/Subtype /Link /A << /S /URI /URI (https://doi.org/10.1103/PhysRevLett.122.212502) >>}%
			Phys. Rev. Lett. {\bf 122}, 212502 (2019).%
			\pdfendlink}
		
		\bibitem{Patel_In} D. Patel, P. C. Srivastava, N. Shimizu, and Y. Utsuno,
		{\color{magenta}
			\pdfstartlink attr{/Border [0 0 0]} user{/Subtype /Link /A << /S /URI /URI (https://doi.org/10.1103/PhysRevC.111.064303) >>}%
			Phys. Rev. C {\bf 111}, 064303 (2025).%
			\pdfendlink}
		
		\bibitem{SNBG1} M. Honma, T. Otsuka, T. Mizusaki, Y. Utsuno, N. Shimizu $et$ $al.$,
		{\color{magenta}
			\pdfstartlink attr{/Border [0 0 0]} user{/Subtype /Link /A << /S /URI /URI (https://www.nishina.riken.jp/researcher/APR/APR047/pdf/64.pdf) >>}%
		{\color{magenta} RIKEN Accel. Prog. Rep. {\bf 47},  64 (2014)}.%
		\pdfendlink}
		
		\bibitem{Utsuno} Y. Utsuno, T. Otsuka, N. Shimizu, M. Honma $et$ $al.$,
		{\color{magenta}
			\pdfstartlink attr{/Border [0 0 0]} user{/Subtype /Link /A << /S /URI /URI (https://doi.org/10.1051/epjconf/20146602106) >>}%
			EPJ Web of Conferences {\bf 66}, 02106 (2014).%
			\pdfendlink}
		
		\bibitem{Vaquero} V. Vaquero, A. Jungclaus, T. Aumann, J. Tscheuschner $et$ $al.$,
		{\color{magenta}
			\pdfstartlink attr{/Border [0 0 0]} user{/Subtype /Link /A << /S /URI /URI (https://doi.org/10.1103/PhysRevLett.124.022501) >>}%
			Phys. Rev. Lett. {\bf 124}, 022501 (2020).%
			\pdfendlink}
		
		\bibitem{KShell} N. Shimizu, T. Mizusaki, Y. Utsuno and Y. Tsunoda,
		{\color{magenta}
			\pdfstartlink attr{/Border [0 0 0]} user{/Subtype /Link /A << /S /URI /URI (https://doi.org/10.1016/j.cpc.2019.06.011) >>}%
			Comput. Phys. Comm. {\bf 244}, 372 (2019).%
			\pdfendlink}
		
		\bibitem{Racah} G. Racah,
		{\color{magenta}
			\pdfstartlink attr{/Border [0 0 0]} user{/Subtype /Link /A << /S /URI /URI (https://doi.org/10.1103/PhysRev.63.367) >>}%
			Phys. Rev. \textbf{63}, 367 (1943).%
			\pdfendlink}
		
		\bibitem{Flowers} B. H. Flowers,
		{\color{magenta}
			\pdfstartlink attr{/Border [0 0 0]} user{/Subtype /Link /A << /S /URI /URI (https://doi.org/10.1098/rspa.1952.0079) >>}%
			Proc. R. Soc. London A \textbf{212}, 248 (1952).%
			\pdfendlink}
		
		\bibitem{Patel_Cd} D. Patel, P. C. Srivastava, N. Shimizu, and Y. Utsuno,
		{\color{magenta}
			\pdfstartlink attr{/Border [0 0 0]} user{/Subtype /Link /A << /S /URI /URI (https://doi.org/10.1103/PhysRevC.109.014310) >>}%
			Phys. Rev. C \textbf{109}, 014310 (2024).%
			\pdfendlink}
		
	\end{thebibliography}
\end{document}